\documentclass[12pt,a4paper]{article}

\usepackage[T2A]{fontenc}

\usepackage{ulem}

\usepackage[maccyr]{inputenc}

\usepackage[russian,english]{babel}

\usepackage[dvips]{color}
\usepackage{epsfig,color}
\usepackage{pstricks,graphicx,epsfig,color,amssymb,amsmath,amscd}
\usepackage{bm}

\newcommand{\be}{\begin{eqnarray}}
\newcommand{\ee}{\end{eqnarray}}

\begin{document}

\begin{center}

{\bf Primordial Black Holes and Antimatter in the Universe and Milky Way 
}\\[2mm]
Plenary talk at 
8th International Conference on Particle Physics and Astrophysics
(ICPPA-2026)\\
27-30  October, 2026
\\[2mm]
\hspace{10mm} A.D. Dolgov\\
Novosibirsk State University\\
\hspace{10mm} 
Novosibirsk 630090
\vspace{10mm} 

\end{center}
 
 \begin{center}
Abstract\\
\end{center}

Possible existence of antimatter in the universe is considered. The necessary conditions for  generation of charge  asymmetry at cosmologically 
large scales are analyzed. The problems of domain walls and spontaneous symmetry breaking are  described. The prediction of a considerable 
amount of antimatter  in the Milky Way and its observational confirmations are discussed.  

\section{Excess of matter over antimatter in cosmology}
\subsection{Sakharov's principles}
{Matter or antimatter content of a galaxy or even of a huge part of the universe with 
very many galaxies
is determined by the process of baryogenesis proposed by}
 A.D. Sakharov~\cite{sakharov}. It is based upon three famous Sakharov's condiitons:\\
{$\bullet$ Non-conservation of baryonic number.}\\
{ $\bullet$ Deviation from thermal equilibrium.}\\
{$\bullet$ {Charge symmetry violation in particle physics.}}\\
{Depending upon the sign of the C(CP) violation amplitude, regions with an 
excess of matter over antimatter 
or vice versa could be formed.
This is naturally realized if charge symmetry, C/CP, is { spontaneously broken} and the regions
with both signs of baryon asymmetry in the universe are created.

Under these assumptions, it is possible to obtain the presently observed value of the relative
baryon number density to the cosmological density of relativistic particles
\begin{equation}
\beta \equiv \frac{N_B-N_{\bar B}}{N_{\gamma}} \approx 6\times 10{-10}
\label{beta}
\end{equation}
where $N_B$ and $N_{\bar B}$ are the number densities of baryons and antibaryons respectively and
 $N_\gamma$ is  the number density of photons. The contemporary value of the latter is
$N_\gamma  = 411/{\rm cm}^3$.

\subsection{Domain wall problem}

However, the idea of spontaneous charge symmetry violation encounters serious
problems. As is argued by Ya.B. Zeldovich, I.Yu. Kobzarev, L.B. Okun~\cite{ZKO}, 
domain walls between matter and
antimatter regions of the size smaller than, but comparable with the cosmological
horizon should have extremely large energy and destroy the observed homogeneity
and isotropy of the universe. So a mechanism of wall destruction seems to be
necessary or domains should be of much smaller size.

On the other hand, if the domain size happened to be too small, they
would mutually annihilate due to particle-antiparticle diffusion,
as is shown by K. Sato,~\cite{sato}. 
To save the domain lives, exponential (inflationary) expansion after spontaneous
CP breaking is needed, which allows the domains to be stretched exponentially.
Hence the radius of the domains at the moment of their formation could be
much greater than the horizon of the standard big bang model at that instant.
Thus spontaneous breaking of charge symmetry implies existence of well
separated matter and antimatter domains with different signs but equal
magnitudes of emerging matter-antimatter asymmetry (i.e. of the
cosmological baryon asymmetry) with the size considerably smaller than the
present day cosmological horizon.

\subsection{Non-conservation of baryons and inflation \label{ss-bar-infl}}

It is interesting, that suffciently long inflation demand
s non-conservation of the
baryon number, as it was noticed by Ya.B. Zeldovich~\cite{Zel-infl}. 
The point is the following: inflation could be realized if the total cosmological
energy density was (approximately) constant.
However, it the baryonic number is conserved, the energy density of baryons
scales as inverse cosmological expansion factor cube or power minus four,
depending upon whether baryons are relativistic or not.
Baryons are known to make about $10^{-6}$ of the total cosmological energy density.
If the  baryon number were conserved
this energy density would rise with respect to the constant energy density which
governs inflation. So it would kill inflation going backward in time in less than 7
Hubble times, while suffcient inflation demands at least 65-70 Hubble times
to solve the problems of the universe homogeneity and isotropy. Thus
Zeldovich concluded: "The idea of inflation unambiguously leads also to the
necessity of baryon nonconservation after the end of inflation."

\section{Antimatter prehistory}

Antimatter is justly associated with Paul Dirac, but still he was not the first
person to make a guess about antimatter. In 1898, 30 years prior to Dirac and one year
after discovery of electron (J.J. Thomson, 1897) Arthur Schuster (another British
physicist) published a paper~\cite{schuster}:
where he conjectured that there could be other sign electricity, antimatter 
and supposed that there might be entire solar systems, made of antimatter,
indistinguishable from ours.
Schuster’s wild guess: matter and antimatter are capable to annihilate and
produce vast energy, though the famous relation between mass and anergy,
$E = mc^2$ was not yet discovered.
Schuster believed that antimatter particles had negative mass and gravitationally
repel from the matter ones.

According to the Schuster conjecture, two such objects on close contact should have vanishing mass!?

Quoting the Schuster paper: “When the year’s work is over and all sense of
responsibility has left us, who has not occasionally set his fancy free to dream
about the unknown, perhaps the unknowable?’...
Astronomy, the oldest and yet most juvenile of the sciences, may still have some
surprises in store. May antimatter be commended to its case".
Except for an incorrect assumption of negative mass of antimatter particles, the
rest of Schuster’s work was ingenuous guess ahead of scientific development for
almost a half of century.

Still the notion of negative mass is discussed even nowadays by some poorly
educated authors.

\section{Antimatter, rediscovery}

The real scientific father of antimatter is definitely Paul Dirac.
According to Werner Heisenberg: “his discovery of antimatter was perhaps the
biggest jump of all big jumps in physics in our century” W. Heisenberg, in "The
Physicist’s Conception of Nature"~\cite{heisenberg} 
Dirac anticipated that there could be antistars and possibly antiworlds in his
Nobel Lecture “Theory of electrons and positrons”, at December 12, 1933
dedicated to his prediction of positrons: ”... It is quite possible that... these stars
being built up mainly of positrons and negative protons. In fact, there may be
half the stars of each kind. The two kinds of stars would both show exactly
the same spectra, and there would be no way of distinguishing them by
present astronomical methods.”

Strictly speaking the last statement is not correct. There are some, though
difficult, may be even unrealistic, ways to distinguish a star from an antistar even
at very large distances as it is shown in ref.~\cite{ANV}. For example,
the emitted radiation from weak decays and its polarization are not exactly the same
and they could be good indicators of a star versus antristar. 
Also the spectrum of emitted neutrinos
versus antineutrinos from supernovae or anti-supernovae would be different. In
the exotic case of CPT violation, when masses of particles and antiparticles and
the decay probabilities are not the same, more interesting possibilities could be
open.

\section{Antimatter in the universe}

Antimatter in the universe at large scales was thoroughly studied by Floyd Stecker.
In his work~\cite{FS-71} a revolutionary statement has been made: that according to
calculation of the cosmological $\gamma$-ray spectrum from matter-antimatter
annihilation in the universe, the similarity of the calculated spectrum with the
observations of the $\gamma$-ray background spectrum above 1 MeV suggests that such
observations may be evidence of the existence of antimatter on a large scale in the universe.

This idea of anti-matter galaxies was later developed in his subsequent papers~\cite{FS-81-1,FS-81-2}
Stecker argued that in the framework of grand unified theories, spontaneous CP
violation leads to a domain structure in the universe with the domains evolving
into separate regions of matter and antimatter excesses. This can result in
population of the universe of matter and antimatter galaxies.

Essentially the same ideas were replicated a year later in ref.~\cite{CKSZ}.

\section{Antigalaxies}

If anti-galaxies exist, they should be quite far from us. Some space is allowed for
them but considerably restricted. It is argued by G. Steigman,
the nearest anti-galaxy should be out of our galaxy cluster and thus
could not be closer than at about 10 Mpc.
In a subsequent paper by the same author~\cite{GS-2}
it is argued that the fraction of antimatter in
Bullet Cluster should be below $3\times 10^{-6}$.

More detailed analysis, performed by A.G. Cohen, A. De Rujula, S.L. Glashow~\cite{CdRG}
permits to conclude that the nearest anti-galaxy should be at
the distance larger than 200 Mpc based on on the bounds on the annihilation.
Future searches for antimatter via cosmic rays could increase this lower bound by
an order of magnitude.

A review of "anti-situation" at the state of art in 2002 is presented in two keynote
lectures at 14th Rencontres de Blois by F.W. Stecker~\cite{stecker-Blois} and A.D. Dolgov~\cite{AD-Blois}
At that time already no doubts remain on abundant existence of antigalaxies.

\section{Search for antimatter in Milky Way}

The conventional cosmological faith required that each galaxy consists only of
matter and any amount of antimatter should be of secondary origin, created via
cosmic ray interactions, and hence negligibly tiny.
The first person who doubted this seemingly evident "fact" was B.P. Konstantinov
with collaborators, initiating the search of galactic antimatter looking for meteors
consisting of antimatter~\cite{konst1,konst2,konst3}.

Konstantinov was strongly criticized by Ya.B. Zeldovich, despite very good
personal relations between them, but Zeldovich was probably acting according to
his credo: "Amicus Plato, sed magis amica veritas" - "Platon is my friend but the
truth is dearer to me".
However, a very strong evidence is now obtained, confirming existence of different
type and noticeable population of Milky Way with antimatter thus supporting
Konstantinov’s "heresy".

\section{Antimatter in the MilkyWay, prediction}
 
 Antimatter population of the Milky Way was predicted in our ancient papers~\cite{DS,DKK}, which we denote
 below as DS and DKK.
At that time nobody believed to that crazy statement  but now antimatter in the Galaxy is observed in
considerable amount.

The mechanism by DS and DKK predicts the log-normal mass spectrum of PBHs
\be
\frac{dN}{dM} = \mu^2 \exp{[-\gamma \ln^2 (M/M_0)], }
\label{dn-dM}
\ee
{with $M_0 = 17 M_\odot$,}
{confirmed by LiGO/Virgo/Kagra data with very good precision.}\\
This agreement permits to hope that the other prediction of the model, namely galactic antimatter can 
also be true. 

\section{PBH Creation Mechanism and antimatter in the Galaxy} 

The proposed mechanism of PBH formation is based on the supersymmetry (SUSY) 
motivated baryogenesis, suggested by Affleck and Dine (AD)~\cite{aff-dine}.} 
SUSY predicts existence of  scalar baryons, i.e. scalar bosons with with non-zero baryonic number, 
{${B\neq 0}$.}
Such bosons may condense along {flat} directions of the quartic potential:
\be
U_\lambda(\chi) = \lambda |\chi|^4 \left( 1- \cos 4\theta \right)
\label{u-of-chi}
\ee
as well as of the mass term, ${ U_m=m^2 \chi^2 + m^{*\,2}\chi^{*\,2}}$:
\be
U_m( \chi ) = m^2 |\chi|^2} {\left[{ 1-\cos (2\theta+2\alpha)} 
\right],
\ee
where ${ \chi = |\chi| \exp (i\theta)}$ and ${ m=|m|e^\alpha}$.
{If ${\alpha \neq 0}$, C and CP would be  broken.} 

In this model  baryonic number is naturally non-conserved because of non-invariance of ${U(\chi)}$
w.r.t. phase rotation in the complex plane $[Re \chi, Im \chi]$. 

Initially, in the course of inflation, ${\chi}$ would evolve away from the origin due to rising quantum fluctuations
and, when inflation terminated, it started to roll  down to the equilibrium point, $\chi =0$,
according to equation analogous to that of Newtonian mechanics:
\be
\ddot \chi +3H\dot \chi +U' (\chi) = 0.
\ee
Baryonic charge of $\chi$:
\be
B_\chi =\dot\theta |\chi|^2
\ee
is analogous to mechanical angular momentum. 
The decays of ${{\chi}}$ transferred
baryonic charge to that of quarks in B-conserving process.
{AD baryogenesis could lead to baryon asymmetry of order of unity, much larger
than the observed  ${\sim 10^{-9}}$.}

If $ { m\neq 0}$, 
the angular momentum, B, is generated by a different 
direction of the  quartic and quadratic valleys at low ${\chi}$.
{If CP-odd phase ${\alpha}$ is small but non-vanishing, both baryonic and 
antibaryonic domains might be  formed}
with possible dominance of one of them.

{Matter and antimatter objects may exist but globally the average baryonic number of the medium
would naturally be non-zero,  ${ B\neq 0}$.}
 
An essential assumption of our papers~\cite{DS,DKK} is the coupling of the
Affleck-Dine field $ \chi$  to the inflaton $ \Phi$:
\be 
U = {g|\chi|^2 (\Phi -\Phi_1)^2}  +
\lambda |\chi|^4 \,\ln \left( \frac{|\chi|^2 }{\sigma^2 } \right)
{{+\lambda_1 (\chi^4 + h.c. ) + 
(m^2 \chi^2 + h.c.). \,\,\,\,\,\,\,\,\,\,\,\,\,\,\,\,\,\,\,\,
}}
\ee
Here $\Phi$ is the inflaton field and $\Phi_1$ is the value of $\Phi$ which it takes during inflation. We need a minor fine-tuning 
requesting that near $\Phi= \Phi_1$ the inflation lasted sufficiently long so that astronomically large but cosmologically
small object could be created. The second term in this expression is the Coleman-Weinberg  potential~\cite{CW}. Its form is not
of much importance for us. Most essential is the first term, which is a general renormalizable coupling of two scalar fields.
Near ${\Phi = \Phi_1}$ the window to the flat direction is open and 
{the field ${\chi}$ could diffuse to large values,} according to quantum diffusion
equation, derived by Starobinsky, generalized to a complex field ${\chi}$. 

If the window to flat direction, when $\Phi \approx \Phi_1$ is open only during a short period,
cosmologically small but possibly astronomically large bubbles with high baryon asymmetry 
could be created, occupying a small fraction of the universe, while the rest of the
universe has normal $\beta \approx 6\cdot 10^{-10}$, created by small $\chi$. 
The bubbles with high $\beta$ would mostly form primordial black holes
This mechanism of
massive PBH formation is quite different from all others considered in the literature. 

The fundament of PBH
creation is build at inflation by making large isocurvature fluctuations at relatively
small scales, with practically vanishing density perturbations.
Initial isocurvature perturbations are in chemical content of massless quarks.
Density perturbations are generated rather late after the QCD phase transition.
The emerging universe looks like a piece of Swiss cheese, where holes are high
baryonic density objects occupying a minor fraction of the universe volume.
Bubbles which are not massive enough to create a black hole could make
clouds of matter and antimatter.

As is shown in our paper~\cite{AD-KP} 
the considered mechanism results in creation of PBHs with
log-normal mass spectrum and central mass $M_0$ equal to the mass inside cosmological horizon 
at the QCD phase transition, which is close to 10 solar masses. The effect of high chemical potential
shifts this value to $17 M_\odot$ according to lattice
calculations of ref.~\cite{ir-ar}.

\section{Antimatter in the Milky Way}

Antimatter is observed in our Galaxy, which was believed earlier to be absolutely 
impossible. The data include:\\
{$\bullet$ positrons,} \\
{$\bullet$ antinuclei,}
observed by the AMS space spectrometer;\\
{ $\bullet$ strong indications to existence of antistars. }

\subsection{Anti-evidence: cosmic positrons} 

Observation of intense 0.511 line, a proof of abundant positron population in the Galaxy. In the central region of the Galaxy electron--positron annihilation proceeds { at a surprisingly high rate,} creating the flux: 
\be\label{flux} 
\Phi_{511 \; {\rm keV}} = { 1.07 \pm 0.03 \cdot 10^{-3} }\; 
{\rm photons \; cm^{-2} \, s^{-1}} .
\ee
{The width of the line is about 3 keV. 
Emission mostly goes from the  Galactic bulge and  at much lower level from the disk, as is observed in refs.~\cite{positrons}}\\
{ Until recently the commonly accepted explanation was that  $\bm{e^+}$ 
are created in the strong magnetic fields of pulsars but the recent results of AMS probably exclude 
this mechanism, since the spectrum of ${ \bar p}$ and $e^+$ at high energies are identical and $\bar p$
cannot be created by such mechanism} as reported in
{L'Aquila Joint Astroparticle Colloquium, 10th November, 2021 by S. Ting.}


\subsubsection{Great Annihilator}

One of the brightest X-ray sources in the region around the Galactic Center got the name Great
Annihilator~\cite{gr-ann}.
Possibly it is a microquasar first detected in soft X-rays by the Einstein Observatory~\cite{Ein-observ}
later observed in hard X-rays by the space observatory “Granat”~\cite{granat}. 

\subsubsection{Positron origin}

{There is no commonly accepted point of view on the origin of the cosmic positrons.} 
{The conventional hypothesis
that positrons are created in strong magnetic fields of pulsars is at odds with the AMS data~\cite{positrons-AMS} }
{because the high energy spectrum of positrons and antiprotons are  {exactly coincide}.} 
The authors conclude
that the mechanism of positrons and antiprotons production are the same, but antiprotons cannot be
created by pulsars.

This conclusion is questioned in ref.~\cite{Kachel}
where it is shown that these features could be consistently explained by a
nearby source which was active
$\sim 2$ Myr ago and has injected $(1-2)\times 10^{50}$  erg in cosmic rays.

A competing option is that positrons are created by the Schwinger process at the horizon 
of small black holes with masses $10^{20}$g, as is suggested in~\cite{BDP}
and discussed in more detail in  ref.~\cite{AD-AR}.

 {One more possibility that is closer to the spirit of this talk is that positrons are primordial, 
 produced in the early universe in relatively small antimatter domains, see DS, DKK.  }


\subsubsection{Anti-evidence: cosmic antinuclei} 
{ In 2018 AMS-02 announced possible observation of six
${\overline{He}^3}$ and two ${\overline{He}^4}$.}\\
A. Choutko,  AMS-02 Collaboration, “AMS Days at La Palma, La Palma, Canary Islands, Spain,” (2018) and
S. Ting, "Latest Results from the AMS Experiment on the International Space Station. Colloquium at CERN, May, 2018".
Recent registration of more events
{L'Aquila Joint Astroparticle Colloquium, 10th November by S. Ting;}
and COSPAR 2022, 16-24 July: 
7 $\overline D$ ($\lesssim 15$ GeV) and 9 $\overline{He}$, 
($\sim 50$ GeV).
{  fraction ${\overline{He}/He \sim10^{-9}}$, too high.}
{ Secondary creation of $\overline{He}^4$ is negligibly weak.}
{ Nevertheless S. Ting expressed hope to observe 
$\overline{Si}$.  } 
{  It is not excluded that the flux of anti-helium is even much higher because low energy 
${\overline{He}}$ may escape registration in AMS.
}


\subsubsection{
Deuterium/Helium problem}
The observed ratio of (anti)deuterium to (anti)helium abundances at high energies is of the order of unity, whereas in standard primordial nucleosynthesis it is less than $10^{-4}$.

{There is noticeable discrepancy between the large fraction of D with respect to He. 
In the case of the standard BBN this ratio
should be much smaller than unity, but the observed one is practically 1.}\\
{ It is usually assumed that the abundances of D and He are determined by BBN with large 
$\beta$ (or $\eta$). However if $\beta \sim 1$ there is no primordial D. }
On the other hand in our scenario  formation of primordial elements takes place inside 
non-expanding compact stellar-like objects with fixed temperature. If the temperature is sufficiently high, this so called BBN may 
stop before abundant He formation 
with almost equal abundances of D and He. One can see that looking at 
abundances of light elements at a function of temperature. 
{If it is so, antistars may have equal amount of 
$\overline{D}$ and $\overline{He}$!!! }


\subsubsection{ Anti-evidence: antistars in the Galaxy} 

Possible discovery of anti-stars in the Galaxy  was announced in ref.~\cite{anti-star-1}
The authors identified the catalog 14 antistar candidates not associated with any objects belonging 
to established gamma-ray source classes and with a spectrum compatible with 
baryon-antibaryon annihilation. The sources of that could be be possibly antistars

A new method has been proposed for identifying antistars in the galaxy based on gamma radiation resulting 
from the de-excitation of atomic states formed by protons and antiprotons, or similar states composed of 
(anti)helium~\cite{bbbdp}.
The interaction of neutral atmospheres or winds from 
antistars with ionised interstellar gas, the hadronic annihilation 
will be preceded by the formation of excited ${p \bar p}$
and $He {\bar p}$ atoms.
These atoms rapidly cascade down to low levels prior to 
annihilation giving rise to a series of narrow lines which can be associated with the hadronic 
annihilation gamma-ray emission.  These lines can be probed in dedicated 
observations by forthcoming sensitive X-ray spectroscopic missions XRISM and Athena and in 
wide-field X-ray surveys like SRG/eROSITA all-sky survey.

In the following work~\cite{BPBBD}
{a mechanism for the formation of antinuclei in the Galaxy in the process of anti-supernova explosions 
has been proposed.
{Possible observable effects are considered}
Quoting the authors: {Possible sources of antinuclei in cosmic rays from
antistars which are predicted in a modified Affleck-Dine baryogenesis scenario by DS (1993) are discussed.}

\subsubsection{Gamma burster from star-antistar collision!?}
 {Very powerful gamma-ray burster (GRB) was reported in M.E. Ravasio, O.S. Salafia, G. Oganesyan, {\it et al}, }
 SCIENCE, 25 Jul 2024,  { 385}, Issue 6707, p. 452; 2303.16223 [astro-ph.HE].\\
 { This event got the nickname: the Brightest Of All Time or the {\ bf BOAT} }
  This extremely  strong GRB occurred in October 2022. 
{A bright megaelectronvolt emission line was observed,}
that appeared 280 seconds after the GRB began and then rapidly faded away while shifting to lower energies. \\
{Usually the gamma-ray spectra of GRBs consist of a smooth continuum without absorption or emission lines.}
{The authors interpret this line as having been produced by the annihilation of electron-positron pairs within the relativistic jet produced by the GRB}
{ possibly emerging from star-antistar annihilation !?}\\
Star-antistar collision, was briefly mentioned in:  A.D. Dolgov
arXiv:2301.01365.  Plenary talk at 36th Rencontres de Physique de la Vall{\'e}e d’Aoste on Results and 
Perspectives in Particle Physics. 
{It may be a quasi-periodic process of a star-antistar direct contact, explosion forcing 
them apart, and possible, but not necessary  return to each other by gravitational attraction.}

\section*{Acknowledgement} The work was supported by the by the state funding for neutrino physics
FSUS-2025-0019.

\end{document}